\pdfoutput=1
\documentclass[sigconf]{acmart}
\AtBeginDocument{%
  }

\copyrightyear{2027}
\acmYear{2027}
\setcopyright{cc}
\setcctype{by}
\acmConference[SIGCSE TS 2027]{Proceedings of the 58th ACM Technical Symposium on Computer Science Education V.2}{February 17--20, 2027}{Sacramento, CA, USA}
\acmBooktitle{Proceedings of the 58th ACM Technical Symposium on Computer Science Education V.2 (SIGCSE TS 2027), February 17--20, 2027, Sacramento, CA, USA}
\acmDOI{10.1145/3857223.3863002}
\acmISBN{979-8-4007-3076-4/2027/02}

\begin{document}

\title{Generating Assignments for Domain-Specific Programming Languages with Retrieval-Augmented Generation}

\author{Rahad Arman Nabid}
\email{rahad.arman.nabid@temple.edu}
\affiliation{%
  \institution{Temple University}
  \city{Philadelphia}
  \state{Pennsylvania}
  \country{USA}
}

\author{Jeni Sorathiya}
\email{jeni.sorathiya@temple.edu}
\affiliation{%
  \institution{Temple University}
  \city{Philadelphia}
  \state{Pennsylvania}
  \country{USA}
}

\author{Stephen MacNeil}
\email{stephen.macneil@temple.edu}
\affiliation{%
  \institution{Temple University}
  \city{Philadelphia}
  \state{Pennsylvania}
  \country{USA}
}

\renewcommand{\shortauthors}{Rahad Arman Nabid, Jeni Sorathiya, and Stephen MacNeil}

\begin{abstract}
Large language models (LLMs) can help instructors quickly draft programming assignments, but it can be challenging to ensure that these assignments are fully aligned with course goals, course-specific software, and programming patterns. This is especially true when instructors use pedagogical libraries or teaspoon languages. We investigate the use of retrieval-augmented generation (RAG) to generate assignments based on BRIDGES, a research toolkit and API designed to support the visualization of data structures. Results show that RAG reduces both the iterations needed to produce functional assignments and the hallucination rate, although some hallucinations persist. These preliminary results suggest that RAG may help streamline assignment creation for libraries and languages that are not well represented in LLM training data.

\end{abstract}

\maketitle

\section{Introduction and Motivation}

Instructors are increasingly using LLMs to generate programming exercises for their students~\cite{jacobs2025unlimited}. To further customize these exercises to the programming patterns used in the course and to align them with learning objectives, researchers have investigated using retrieval-augmented generation (RAG) to provide course context to the LLM~\cite{dakshit2024faculty, miroyan2025analyzing}. However, generating programming exercises can be particularly challenging for low-resource programming environments, where APIs and code examples are less frequently represented in training data. LLMs may therefore hallucinate nonexistent function calls when generating exercises for these environments. Many introductory computing courses use simplified programming environments and libraries designed to support novice programmers. Guzdial et al. describe these as \emph{teaspoon languages}~\cite{guzdial2023putting}, which provide a constrained language that allows students to do meaningful things without the complexity of general-purpose languages. Examples include teaspoon languages such as Pixel Equations and Charla-bot~\cite{guzdial2023putting}, as well as educational APIs such as BRIDGES~\cite{burlinson2016bridges}, Media Computation~\cite{guzdial2003media}, and Turtle graphics~\cite{abelson1986turtle}. In this paper, we investigate whether RAG can support the generation of programming assignments for these environments. Using the BRIDGES API, a library that helps students create visualizations to understand data structure and algorithm concepts, we compare RAG with a baseline LLM without retrieval to answer these research questions:

\begin{itemize}
\item[\textbf{RQ1:}] How effective is RAG in improving the quality of programming assignments?
\item[\textbf{RQ2:}] How cost-effective are RAG-generated programming assignments?
\end{itemize}

\vspace{-3mm}

\section{Methodology}

\begin{figure*}[h]
    \centering
    \includegraphics[width=.60\linewidth]{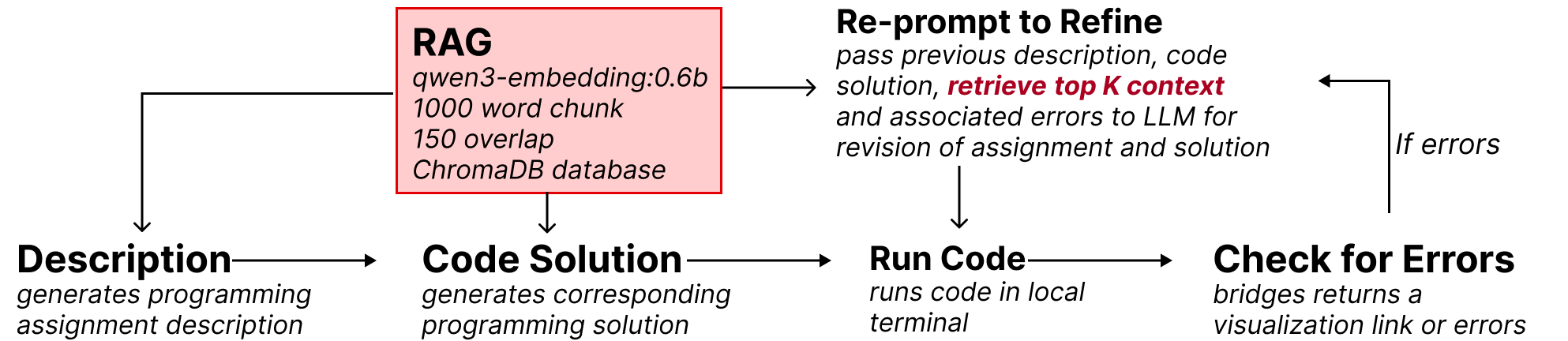}
    \caption{Programming assignment generation pipeline with the LLM and RAG}
    \label{fig:pipeline}
\end{figure*}

\subsection{Assignment Generation}
We generated 100 programming assignments with the help of a data structures and algorithms instructor from an R1 university. The instructor reviewed the prompts to ensure that they reflected their approach. Half of the assignments were generated with the LLM (GPT-5) alone and half with RAG, using combinations of 25 ACM curricular topics~\cite{goncharow2021mapping} and ten BRIDGES datasets selected at random. In both conditions, the LLM first generated the assignment description and then the corresponding code solution. Each code solution was executed in the BRIDGES environment to check whether it ran without errors and produced the expected visualization. If the code failed, we iterated up to three times, refining the assignment description each time. In the RAG condition, each generation step retrieved the five most relevant API documentation chunks.

\begin{figure}[t]
    \centering
    \includegraphics[width=0.78\linewidth]{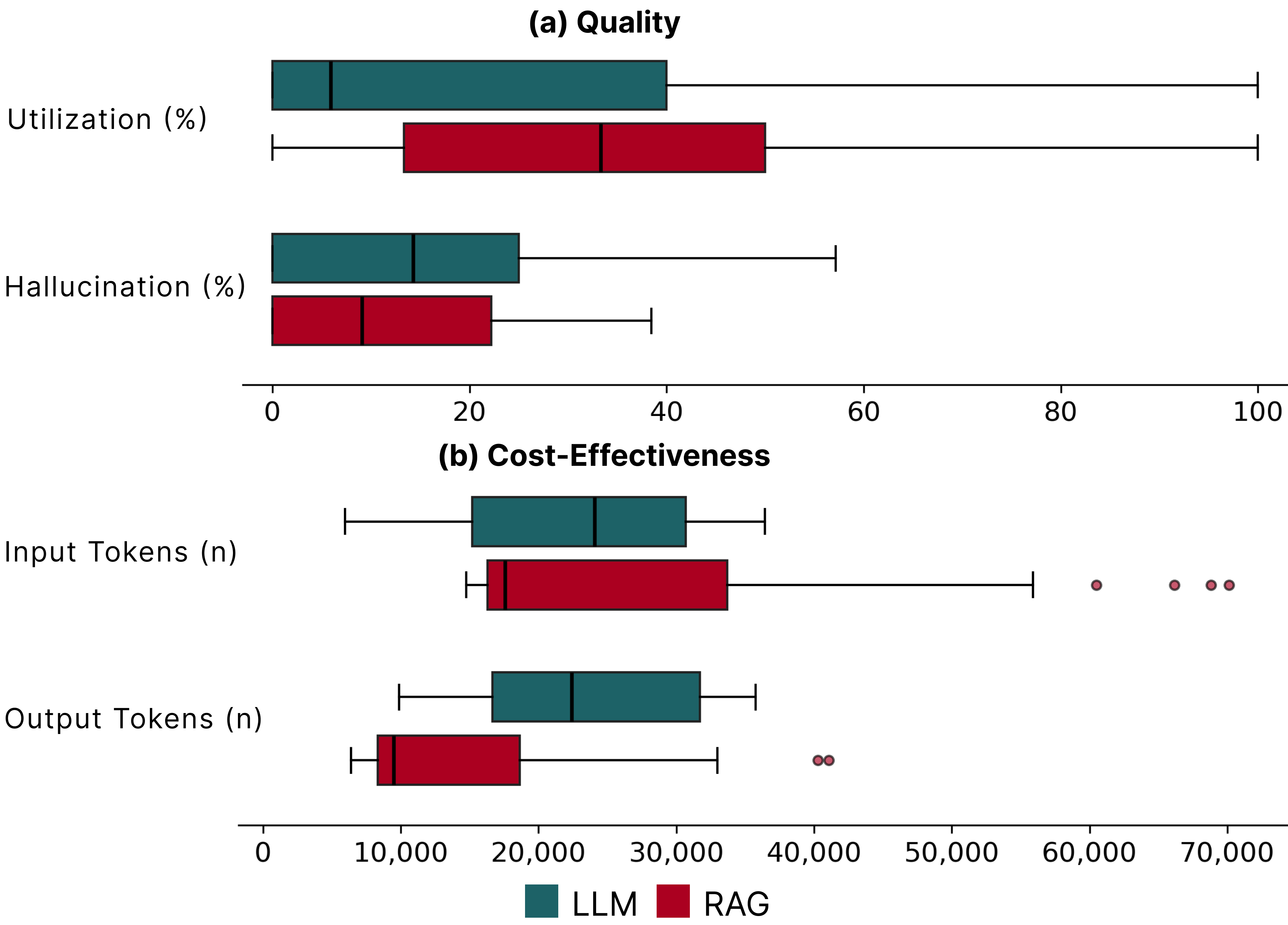}
    \caption{LLM vs.\ RAG assignments: (a) quality 
    (API utilization, hallucination rate) and 
    (b) cost (input/output tokens).}
    \label{fig:results}
\end{figure}

\subsection{Evaluating Quality and Costs}
We evaluated the quality of the generated assignments using three metrics: API utilization, hallucination rate, and functionality~\cite{jacobs2025unlimited}. We consider technical correctness a prerequisite for pedagogical usefulness because assignments containing nonexistent APIs or nonfunctional solutions may be difficult for instructors to identify. \textbf{API utilization} measures the proportion of relevant APIs used; \textbf{hallucination rate} measures the proportion of referenced APIs absent from the BRIDGES documentation; and \textbf{functionality} indicates whether the solution was executable initially or within three repair attempts. We also recorded whether any attempt produced a logged error or exception, and we manually coded these errors using a deductive approach. To assess cost-effectiveness, we recorded input and output tokens, completion time, and estimated token costs. We compared the RAG and LLM-only conditions on each metric using Fisher's exact tests for binary outcomes and Mann--Whitney U tests for numerical outcomes. We applied the Holm correction to control for false positives from multiple comparisons.

\section{Preliminary Results}
\subsubsection*{RQ1: Assignment Quality}
RAG produced more functional assignments than the LLM (88\% vs.\ 68\%). LLM-generated assignments frequently failed to produce a BRIDGES visualization link or produced errors that prevented the code solution from running. Among successful runs, RAG required a median of one attempt, whereas the LLM required a median of two attempts.

Higher functionality did not translate into consistently better API utilization. RAG-generated assignments had higher API utilization than LLM-generated assignments ($\tilde{x} = 33.3\%$ vs.\ $5.9\%$; Figure~\ref{fig:results}(a)), which is expected because RAG retrieves relevant APIs from the ChromaDB database, though the difference was not statistically significant. Investigating the cause of low utilization further, we found that RAG may favor one concept while overlooking others. Assignments covering multiple concepts had lower median API utilization than those covering one concept. For example, an assignment on \emph{Graph Representations} and \emph{Sorting} referenced graph APIs but missed sorting-associated APIs.

Finally, RAG-generated assignments also had slightly lower hallucination rates than LLM-generated assignments ($\tilde{x} = 9.09\%$ vs.\ $14.29\%$). API hallucination was common across both approaches (79/100 assignments with logged errors or exceptions, including some that subsequently succeeded), most often through unavailable methods or attributes (e.g., \texttt{GraphAdjList.}\allowbreak\texttt{add\_node()}), unsupported arguments (e.g., \texttt{assignment\_}\allowbreak\texttt{number} in \texttt{Bridges()}), and undefined names. Because RAG retrieves only the top five relevant documents, we hypothesize that incomplete retrieval leaves gaps that the LLM fills with plausible but undocumented API references.

\subsubsection*{RQ2: Cost-Effectiveness}
RAG-generated assignments required fewer resources than those generated by the LLM. RAG reduced input token consumption ($\tilde{x} = 17{,}587$ vs.\ $24{,}082$) and output token consumption ($\tilde{x} = 9{,}490$ vs.\ $22{,}419$). These reductions translated into a lower estimated generation cost per assignment ($\tilde{x} = \$0.0047$ vs.\ $\$0.0101$), a reduction of approximately 54\%, particularly because output tokens are more expensive than input tokens. Finally, RAG also required less generation time ($\tilde{x} = 89.9$ vs.\ $176.7$ seconds).

\section{Implications and Future Work}
Our results suggest that RAG could help instructors generate assignments that adhere to course-specific APIs, such as BRIDGES. However, our initial findings suggest that RAG does not consistently improve API utilization or reduce hallucinations. Furthermore, BRIDGES is not entirely private; some information about it is available online, which might affect hallucinations. Our evaluation was limited to assignments generated in collaboration with one instructor using a single dataset. Future work will involve expert evaluation with multiple datasets to measure pedagogical value, followed by classroom studies examining student learning.

\bibliographystyle{ACM-Reference-Format}
\bibliography{sigconf}

\end{document}